\documentclass[11pt]{article}

\usepackage[a4paper,margin=1in]{geometry}
\usepackage[T1]{fontenc}
\usepackage{textcomp}
\usepackage{mathptmx}
\usepackage{courier}
\usepackage[hyphens]{url}
\usepackage[protrusion=true,expansion=false]{microtype}
\usepackage{amsmath,amssymb,amsthm,mathtools}
\usepackage{booktabs}
\usepackage{enumitem}
\usepackage{tikz}
\usetikzlibrary{arrows.meta,positioning,calc,decorations.pathreplacing}
\usepackage[colorlinks=true,linkcolor=blue!45!black,citecolor=blue!45!black,
            urlcolor=blue!55!black]{hyperref}

\newtheorem{theorem}{Theorem}
\newtheorem{proposition}[theorem]{Proposition}
\newtheorem{lemma}[theorem]{Lemma}

\theoremstyle{definition}
\newtheorem{definition}[theorem]{Definition}
\newtheorem{remark}[theorem]{Remark}

\DeclareMathOperator{\Ent}{H}
\newcommand{\W}{W}
\newcommand{\Wz}{\W_{0}}
\newcommand{\CT}{C_{T}}
\newcommand{\Cinf}{C_{\infty}}
\newcommand{\hstar}{h_{*}}
\newcommand{\Prob}{\mathbb{P}}
\newcommand{\Q}{\mathbb{Q}}
\newcommand{\eqdef}{\vcentcolon=}
\newcommand{\Ctwoval}{\tfrac{13}{4}-\tfrac{3}{8}\log_{2}3}
\newcommand{\Cthreeval}{\tfrac{145}{32}-\tfrac{27}{64}\log_{2}3}
\newcommand{\Uthree}{U_{3}}
\newcommand{\Uthreeval}{\tfrac{151}{32}-\tfrac{1}{64}\bigl(15\log_{2}3+5\log_{2}5+7\log_{2}7\bigr)}
\newcommand{\addgap}{\tfrac{5}{4}-\tfrac{3}{8}\log_{2}3}

\title{The seed entropy of exact causal channel realizations:\\[2pt]
\large an exact two-use value and a three-use construction}
\author{Santiago Maniches\\[2pt]
\normalsize Independent Researcher, South Orange, New Jersey, USA\\
\normalsize ORCID:\ 0009-0005-6480-1987 \quad\textbullet\quad
\texttt{santiago.maniches@proton.me}}
\date{September 2026; revised December 2026}

\begin{document}
\maketitle

\begin{abstract}
\noindent
Fix a finite memoryless channel $\W$ and a horizon $T\ge 1$. A random
deterministic prefix-causal strategy is a response tree, drawn once in advance,
that specifies an output for every input prefix; it \emph{exactly realizes} $T$
uses of $\W$ if, for every input sequence, the outputs it produces have the joint
law of $T$ independent channel uses. Let $\CT(\W)$ be the least Shannon entropy of
such a random strategy. If randomness may instead be drawn as the inputs arrive,
simulation costs only the entropy along the realized path; a seed fixed in advance
must also specify responses on branches that no single trajectory will ever
visit. This creates an additional burden, but also a freedom: outputs on mutually
unobservable branches may share randomness without affecting exactness. For $T=1$ the problem is the minimum-entropy
coupling of the rows of $\W$; for $T\ge2$ it appears not to have been studied in
this exact, input-oblivious form. We determine the two-use value for the channel
$\Wz=\bigl((\tfrac14,\tfrac34),(\tfrac12,\tfrac12)\bigr)$:
\[
   C_{2}(\Wz)=\tfrac{13}{4}-\tfrac{3}{8}\log_{2}3=2.6556390622\ldots,
\]
by exhausting the vertices of a five-variable projection of the feasible polytope
in exact arithmetic (the lower bound) against one explicit seven-atom strategy
(the upper bound). We give in full two explicit $18$-atom strategies for three
uses, each verified against all $64$ defining equations in exact arithmetic. The
first has entropy
$\tfrac{145}{32}-\tfrac{27}{64}\log_{2}3=3.8625939450\ldots$, and its two-use
prefix is strictly costlier than the optimal two-use strategy. The second has the
smaller entropy
\[
   \Uthree=\Uthreeval\approx3.8588193369,
\]
and its two-use prefix is optimal; it shows that Conjecture~14 of version~1 of
this paper is false. Whether an entropy-optimal three-use realization can have an
entropy-optimal two-use prefix remains open. Subadditivity guarantees that the
asymptotic rate
\[
   \Cinf(\W):=\lim_{T\to\infty}\frac{\CT(\W)}{T}
\]
exists. Its value is not determined here; the results give
$\CT(\Wz)\ge T+\addgap$ for every $T\ge2$, and
\[
   1\le\Cinf(\Wz)\le\tfrac13\,\Uthree\approx1.2862731123.
\]
\end{abstract}

\tableofcontents

\section{Introduction}
\label{sec:intro}

A memoryless channel returns an output symbol at random for each input symbol,
independently at each use. Suppose we want to simulate $T$ uses of such a channel
under one restriction: all randomness must be drawn \emph{before} any input is
seen, and after that the outputs must be a deterministic function of the inputs
received so far. We draw a complete response tree $S$, a rule that says, for
every possible input prefix, what the next output is, and then read outputs off
$S$ as inputs arrive. We insist that this be indistinguishable from the real
channel: for \emph{every} input sequence, the outputs produced must have exactly
the joint law of $T$ genuine independent uses. The question is how little
randomness the draw of $S$ can consume, measured by its Shannon entropy
$\Ent(S)$, which by the Knuth--Yao theorem~\cite{KnuthYao76} is, up to two bits,
the expected number of fair coin flips needed to produce the draw exactly. We call
the minimum $\CT(\W)$ the \emph{seed entropy} of horizon $T$.

Why insist on drawing everything in advance? Because the alternative is
comparatively easy, and the difference is the whole subject. If randomness may be
generated as the inputs arrive, exact simulation costs about the entropy along the
realized path, at most $T\hstar(\W)+O(1)$ fair bits, where
$\hstar(\W)=\max_x\Ent(\W(\cdot\mid x))$; one samples each output when its input
appears and never thinks about the inputs that did not. A seed fixed before the
first input is seen has no such luxury. It must specify a response at every node
of the input tree, including the exponentially many nodes that the realized
trajectory will never visit. That is the burden. But it also creates a freedom:
two nodes that no single input sequence can both visit are never observed
together, so a strategy may correlate their outputs, or make one a function of the
other, without affecting exactness. How much entropy this freedom can save is the
question of this note, and $T=2$ is the first horizon at which the causal tree
structure enters.

The problem also has a natural game-theoretic reading. A channel used independently at
every node of the input tree is a \emph{behavioral} strategy in Kuhn's
sense~\cite{Kuhn53,MSZ13}; a random response tree is a \emph{mixed} strategy.
Kuhn's theorem guarantees that some mixed strategy is realization-equivalent to
the behavioral one, but says nothing about its cost. The naive choice, drawing
every node's output independently, has entropy
$\sum_{\text{nodes}}\Ent(\W(\cdot\mid x))$, exponential in $T$; concatenating
optimal single-use strategies costs $T\,C_1(\W)$, linear in $T$. For $\Wz$,
neither bound is tight: the seed entropy asks for the cheapest
realization-equivalent mixed strategy, and already at $T=2$ the optimum lies
strictly below independent composition.

\paragraph{Results.} For the channel
$\Wz=\bigl((\tfrac14,\tfrac34),(\tfrac12,\tfrac12)\bigr)$ we prove:
\begin{enumerate}[itemsep=2pt,topsep=2pt]
  \item $C_1(\Wz)=\tfrac32$, a two-marginal minimum-entropy coupling
  (Section~\ref{sec:T1}).
  \item $C_2(\Wz)=\Ctwoval$, exactly. Entropy is concave, so a minimizer sits at a
  vertex; the $16\,160$ vertices are exhausted in exact arithmetic for the lower
  bound, and a written-out seven-atom strategy meets it from above
  (Section~\ref{sec:T2}).
  \item The optimal two-use strategies are rigid: there are exactly $128$, all
  supported on seven response trees with masses $(4,3,3,2,2,1,1)/16$
  (Section~\ref{sec:opt-struct}).
  \item An explicit $18$-atom three-use strategy of entropy
  $\Cthreeval=3.8625\ldots$, verified against all $64$ equations
  (Section~\ref{sec:T3}). It costs less than concatenation although its two-use
  prefix is strictly worse than optimal (Section~\ref{sec:dynamic}).
  \item A second explicit $18$-atom three-use strategy, verified in the same way,
  of smaller entropy $\Uthree\approx3.8588$, given exactly in~\eqref{eq:U3}, whose
  two-use prefix is optimal (Section~\ref{sec:dynamic}). It gives
  $\Cinf(\Wz)\le\Uthree/3\approx1.2863$, and it shows that Conjecture~14 of
  version~1 of this paper is false.
  \item Subadditivity, and the lower bound $\CT(\Wz)\ge T+\addgap$ for every
  $T\ge2$ (Section~\ref{sec:bounds}).
\end{enumerate}
Section~\ref{sec:open} states what this paper leaves open, chiefly the asymptotic
rate, and discusses the limits of the present results. All computer-assisted
calculations used to certify proved statements are carried out in exact rational
or exact integer arithmetic and are reproducible from the ancillary files
accompanying this submission (Appendix~\ref{app:repro}).

\section{Relation to existing work}
\label{sec:related}

The quantity $\CT$ has a genealogy rather than a single antecedent. Its one-use
case is a known problem; its tree structure is the mixed-versus-behavioral
distinction of game theory; its ambition, reproducing a channel from a randomness
budget, belongs to channel simulation. What appears to be new is the combination:
a finite horizon, a single seed committed before any input, and exactness demanded
of every input sequence at once.

\paragraph{One use is a minimum-entropy coupling.} For $T=1$ a random strategy
is a joint law of the outputs $(f(x))_{x\in\mathcal X}$ whose $x$-th marginal is
the row $\W(\cdot\mid x)$, with no joint constraint; minimizing its entropy is the
\emph{minimum-entropy coupling} problem for the rows of $\W$. Equivalently, it is
the least entropy of a seed $Z\perp X$ with $Y=f(X,Z)$ in the functional
representation lemma~\cite{ElGamalKim11}; this equivalence is stated explicitly
in~\cite{Li21,ShkelYadav23}, where the minimum is read, in Shannon's picture of a
channel as a function of input and noise, as the least entropy of the channel's
noise source. Our $C_T$ is the causal $T$-use extension of that quantity with a
single noise draw. The one-use problem is NP-hard in
general~\cite{Vidyasagar12,KSS15}, with a documented relation to
\textsc{Subset Sum} and \textsc{3-Partition}~\cite{KSS15}, and has a substantial
literature of approximation algorithms and lower
bounds~\cite{KDVH17,CGV19,Li21,Compton22,CKQGK23,ShkelYadav23}; the simplest
lower bound there, the largest row entropy, is the one-use case of the floor
$T\hstar$ from which our path bound (Proposition~\ref{prop:lb}) starts. The observation that an optimal coupling sits
at a vertex of the transportation polytope, which makes exact enumeration
possible in small instances, is made explicit in~\cite{CKQGK23}; our two-use
computation is a tree-structured instance of the same principle.

\paragraph{Multiple uses and causality.} For $T\ge 2$ the constraint set is no
longer a single transportation polytope: the outputs are indexed by the nodes of
the input tree, and independence is required only along root-to-leaf paths
(Lemma~\ref{lem:node}). This is the mixed-versus-behavioral distinction of
Kuhn~\cite{Kuhn53}, who established equivalence under perfect recall without
attaching a cost to the mixed strategy. The nearest prior result we know of is
Koller and Megiddo's~\cite{KollerMegiddo96}: for any behavioral strategy there is
a realization-equivalent mixed strategy whose \emph{support} is at most the size
of the game tree, computable in polynomial time. Their realization constraint is
closely aligned with ours, but the objective is support size rather than Shannon
entropy; since $\Ent(S)\le\log|\operatorname{supp}S|$, for fixed finite alphabets
their support bound gives an $O(T)$ entropy upper bound. For $\Wz$ the
concatenation bound $T\,C_1$ is sharper, and the supports of the
strategies constructed here (seven trees at $T=2$, eighteen at $T=3$) are smaller
than the $16$ and $64$ input-output histories of the corresponding trees. The same mixed-strategy
view underlies randomized online algorithms, which are distributions over
deterministic ones~\cite{BBKTW94}, and Main and Randour~\cite{MainRandour22}
classify finite-memory strategies by whether randomness enters at initialization
(as here), in outputs, or in transitions. Randomness as a resource for
\emph{sequential} play has been studied in repeated games with bounded
entropy~\cite{NeymanOkada00,HNU16,ValizadehGohari19} and games with costly
randomization~\cite{HalpernPass15}; there the criterion is payoff or equilibrium
under an entropy budget, not exact reproduction of a prescribed behavioral
strategy on every history. We have not found prior work that studies this
finite-horizon entropy minimization under the same uniform exact-realization
constraint.

\paragraph{The adaptive baseline.} If randomness may be drawn as the inputs
arrive, exact sampling along the realized path $x^T$ costs about
$\sum_t\Ent(\W(\cdot\mid x_t))$ fair bits: within two bits per step by Knuth and
Yao~\cite{KnuthYao76}, and within three bits in total by the interval
algorithm~\cite{HanHoshi97} (see also~\cite{DraperSaad25} for bounded-space
schemes approaching the entropy rate). That is at most $T\hstar+O(1)$ on every
path. The seed entropy instead pays for every counterfactual branch at once:
Proposition~\ref{prop:lb} gives $\CT(\W)\ge(T-1)\hstar(\W)+C_1(\W)$ for every
$T\ge1$, and for $\Wz$ it gives $\CT(\Wz)\ge T+\addgap$ for every $T\ge2$. The excess $D_T=\CT-T\hstar$ is therefore the
price of committing to the whole response tree before the first input is
seen, and whether that price grows linearly in $T$ is not determined here
(Section~\ref{sec:open}).

\paragraph{Channel simulation and synthesis.} A large literature simulates a
channel from shared randomness and communication: Wyner's common
information~\cite{Wyner75}, the reverse Shannon theorem~\cite{BSST02,Winter02},
channel synthesis~\cite{Cuff13}, coordination capacity~\cite{CPC10}, the
communication complexity of correlation~\cite{HJMR10}, and the strong functional
representation lemma of Li and El Gamal~\cite{LiElGamal18}, which represents any
$Y$ as a function of $(X,Z)$ with $Z\perp X$ and bounds $\Ent(Y\mid Z)$ near
$I(X;Y)$; the area is surveyed in~\cite{Li24}. Exact (as opposed to approximate) synthesis has been characterized in
special cases~\cite{KLEG14,YuTan20}, and a sequential variant with block coding
appears in~\cite{YuAnantharam22}. These settings differ from ours in three ways
that change the object: they fix an input distribution and measure rates
asymptotically or bound a conditional entropy, whereas we require exactness for
\emph{every} input sequence (input-oblivious), use no communication, and minimize
the total entropy of the seed at a finite horizon. The single-use functional
representation $Y=f(X,Z)$, $Z\perp X$~\cite{ElGamalKim11,LiElGamal18} is
our $T=1$ object; minimizing $\Ent(Z)$ there is the coupling problem above.

\paragraph{Random mapping representations.} A Markov kernel can also be realized
by a random map: Yano and Yasutomi~\cite{YanoYasutomi11} realize an ergodic
finite-state Markov chain as a random walk on a road-colored graph, and study the
\emph{redundancy} of such a realization~\cite{YanoYasutomi12}: the extra entropy
$h(\mu)-h(Y)$ divided by $h(\mu)$, where $h(\mu)$ is the entropy of the law $\mu$
of the driving i.i.d.\ maps and $h(Y)$ is the entropy rate of the chain. Their notion of
redundancy provides an analogue of our excess $D_{T}=\CT-T\hstar$. Two differences
are especially relevant here: their driving randomness is an i.i.d.\ sequence of
maps consumed as the chain evolves, whereas ours is a single tree drawn in
advance; and their process is autonomous, whereas ours must realize the channel
for every exogenous input sequence.

We have not found an equivalent finite-horizon formulation in the sources
reviewed. The novelty statements here are therefore limited to the specific
formulation and results proved below.

\section{Definitions}
\label{sec:def}

\begin{definition}[Strategy and realization]
\label{def:realization}
Fix a channel $\W$ with input alphabet $\mathcal{X}$ and output alphabet
$\mathcal{Y}$, given by a stochastic matrix $\W(y\mid x)$. A \emph{deterministic
prefix-causal strategy} for horizon $T$ is a family of functions
\[
   f_{t}\colon \mathcal{X}^{t}\to\mathcal{Y},\qquad t=1,\dots,T .
\]
Given an input sequence $x^{T}=(x_{1},\dots,x_{T})$ it produces the outputs
$y_{t}=f_{t}(x_{1},\dots,x_{t})$; the output at time $t$ depends only on inputs up
to time $t$. A \emph{random strategy} $S$ is a probability distribution over such
families. It is an \emph{exact realization} of $\W$ over $T$ uses if, for every
$x^{T}\in\mathcal{X}^{T}$,
\begin{equation}
\label{eq:realize}
   \Prob\bigl(f_{1}(x_{1})=y_{1},\dots,f_{T}(x_{1},\dots,x_{T})=y_{T}\bigr)
   \;=\;\prod_{t=1}^{T}\W(y_{t}\mid x_{t})
   \qquad\text{for all } y^{T}\in\mathcal{Y}^{T}.
\end{equation}
The \emph{seed entropy} of horizon $T$ is
\[
   \CT(\W)\;\eqdef\;\min\bigl\{\,\Ent(S) : S \text{ is an exact realization of }
   \W \text{ over } T \text{ uses}\,\bigr\}.
\]
The minimum is attained: the feasible set is a nonempty compact polytope of
distributions over the finitely many deterministic strategies (nonempty because
drawing every node's output independently is feasible), and entropy is
continuous.
\end{definition}

Throughout, $\log$ is base $2$ and entropy is in bits. We write
$\hstar(\W)\eqdef\max_{x}\Ent(\W(\cdot\mid x))$ for the largest single-use output
entropy; it is the trivial per-use floor. The channel of interest is
\begin{equation}
\label{eq:W0}
   \Wz:\qquad \W(\cdot\mid 0)=\bigl(\tfrac14,\tfrac34\bigr),\qquad
              \W(\cdot\mid 1)=\bigl(\tfrac12,\tfrac12\bigr),
\end{equation}
with output alphabet $\{0,1\}$; $\hstar(\Wz)=1$, attained at input $1$.

\begin{remark}[Why independent single-use copies need not be optimal]
Concatenating $T$ independent optimal single-use realizations is feasible and
costs $T\,C_1(\W)$, but it need not minimize seed entropy.
Equation~\eqref{eq:realize} constrains the joint law along every input path while
leaving freedom to correlate responses on branches that no single path observes
simultaneously. Such correlations can reduce seed entropy without changing any
required path law. The naive independent draw at every node is also feasible but
costs $\sum_{\text{nodes}}\Ent(\W(\cdot\mid x))$, exponential in $T$.
\end{remark}

\section{A single use}
\label{sec:T1}

For one use a deterministic strategy is a pair $(f_{1}(0),f_{1}(1))\in\{0,1\}^2$,
and a random strategy is a joint law of two bits $A=f_1(0)$, $B=f_1(1)$. Condition
\eqref{eq:realize} says precisely that $A\sim(\tfrac14,\tfrac34)$ and
$B\sim(\tfrac12,\tfrac12)$, with no joint constraint, so $C_{1}(\W)$ is the
minimum joint entropy of two bits with prescribed marginals, a minimum-entropy
coupling~\cite{KSS15}.

\begin{proposition}
\label{prop:C1}
$C_{1}(\Wz)=\tfrac32$.
\end{proposition}

\begin{proof}
The couplings form a one-parameter family: with $t=\Prob(A=0,B=0)\in[0,\tfrac14]$
the four joint masses are $(t,\ \tfrac14-t,\ \tfrac12-t,\ \tfrac14+t)$. Their
entropy is strictly concave in $t$ on $[0,\tfrac14]$, so its minimum is at an
endpoint. Both endpoints give the mass multiset $\{\tfrac12,\tfrac14,\tfrac14,0\}$,
of entropy $\tfrac12\cdot1+2\cdot\tfrac14\cdot2=\tfrac32$.
\end{proof}

\begin{remark}
Strict concavity is why the minimizer sits at a vertex of the coupling polytope.
The same vertex principle, in a higher-dimensional form, drives the two-use result.
\end{remark}

\section{The node-variable formulation}
\label{sec:node}

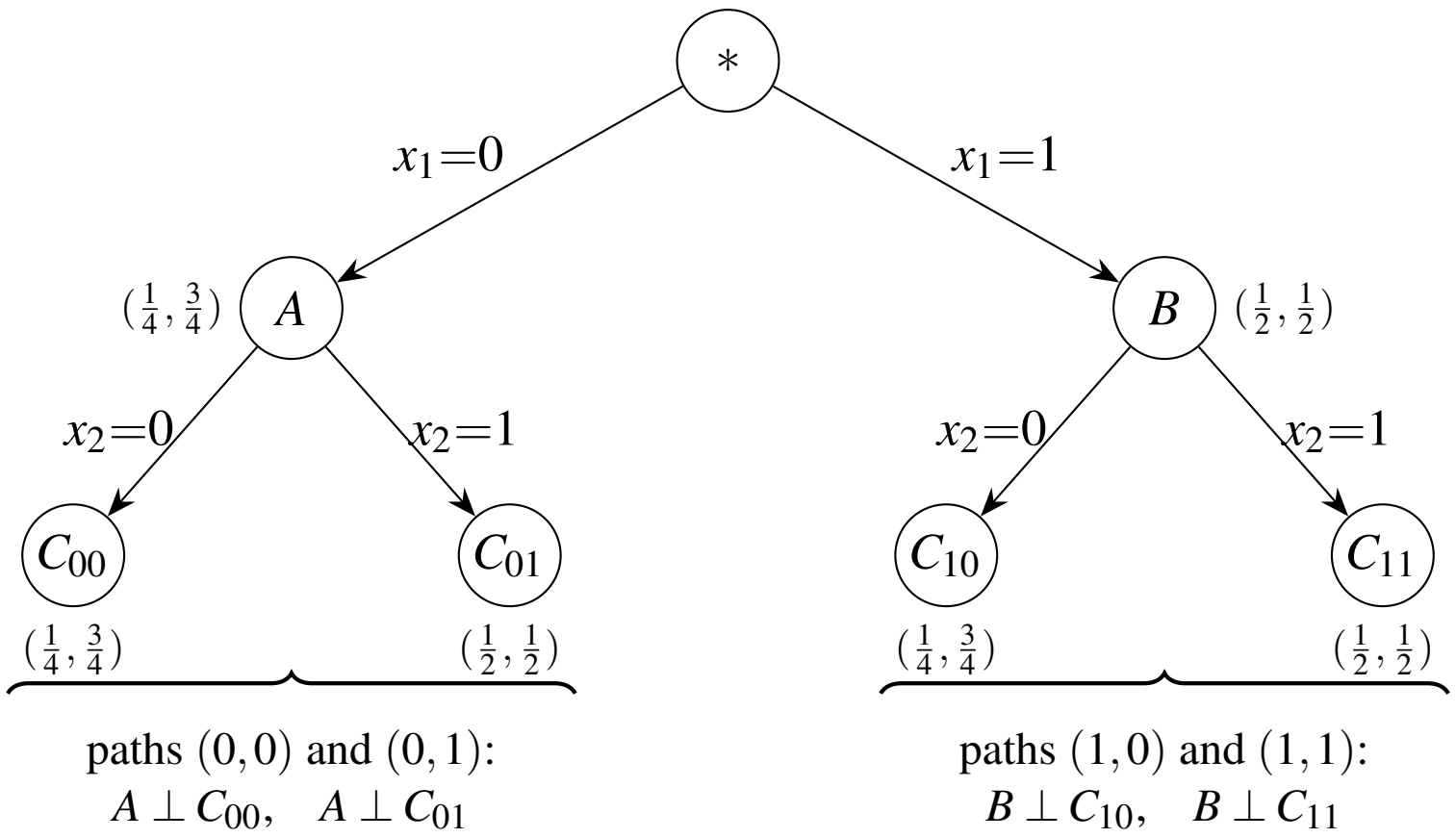
\begin{figure}[h]
\centering
\begin{tikzpicture}[
   every node/.style={font=\small},
   nd/.style={circle,draw,minimum size=7mm,inner sep=0pt},
   mg/.style={font=\scriptsize,inner sep=1pt},
   >={Stealth[length=2mm]}]
  \node[nd] (r) at (0,0) {$\ast$};
  \node[nd] (A) at (-3,-1.7) {$A$};
  \node[nd] (B) at (3,-1.7) {$B$};
  \node[nd] (c00) at (-4.5,-3.4) {$C_{00}$};
  \node[nd] (c01) at (-1.5,-3.4) {$C_{01}$};
  \node[nd] (c10) at (1.5,-3.4) {$C_{10}$};
  \node[nd] (c11) at (4.5,-3.4) {$C_{11}$};
  \draw[->] (r) -- (A) node[midway,above left,inner sep=1pt] {$x_1{=}0$};
  \draw[->] (r) -- (B) node[midway,above right,inner sep=1pt] {$x_1{=}1$};
  \draw[->] (A) -- (c00) node[midway,left,inner sep=1.5pt] {$x_2{=}0$};
  \draw[->] (A) -- (c01) node[midway,right,inner sep=1.5pt] {$x_2{=}1$};
  \draw[->] (B) -- (c10) node[midway,left,inner sep=1.5pt] {$x_2{=}0$};
  \draw[->] (B) -- (c11) node[midway,right,inner sep=1.5pt] {$x_2{=}1$};
  \node[mg,left=2pt of A] {$(\tfrac14,\tfrac34)$};
  \node[mg,right=2pt of B] {$(\tfrac12,\tfrac12)$};
  \node[mg,below=2pt of c00] {$(\tfrac14,\tfrac34)$};
  \node[mg,below=2pt of c01] {$(\tfrac12,\tfrac12)$};
  \node[mg,below=2pt of c10] {$(\tfrac14,\tfrac34)$};
  \node[mg,below=2pt of c11] {$(\tfrac12,\tfrac12)$};
  \draw[decorate,decoration={brace,amplitude=4pt},thick]
     (-4.95,-4.35) -- (-1.05,-4.35)
     node[midway,below,yshift=-3pt,font=\footnotesize,align=center]
     {paths $(0,0)$ and $(0,1)$:\\ $A\perp C_{00}$,\quad $A\perp C_{01}$};
  \draw[decorate,decoration={brace,amplitude=4pt},thick]
     (1.05,-4.35) -- (4.95,-4.35)
     node[midway,below,yshift=-3pt,font=\footnotesize,align=center]
     {paths $(1,0)$ and $(1,1)$:\\ $B\perp C_{10}$,\quad $B\perp C_{11}$};
\end{tikzpicture}
\caption{The depth-two input tree for $\Wz$. Each node carries the output bit
assigned to that input prefix, with its required marginal beside it; edge labels
are the input symbol. Each root-to-leaf path has two nodes, and
Lemma~\ref{lem:node} requires the two node-variables on a path to be
independent. No equation relates $C_{00}$ to $C_{01}$, or $C_{10}$ to $C_{11}$
(no input sequence visits both), and nothing links the left block
$\{A,C_{00},C_{01}\}$ to the right block $\{B,C_{10},C_{11}\}$. Outputs at nodes
that no input sequence visits together may therefore share randomness without
affecting exactness; Section~\ref{sec:opt-struct} shows that the optimal two-use
realizations exploit this freedom.}
\label{fig:tree}
\end{figure}

For $T\ge 2$ it helps to index the unknowns by the nodes of the input tree. The
nodes are the nonempty input prefixes $x^{t}$, $1\le t\le T$; for $T=2$ over a
binary input alphabet there are $2+4=6$. To each node $v=x^{t}$ attach the output
bit $Y_{v}=f_{t}(x^{t})$; a random strategy is a joint law of $(Y_{v})_{v}$.
Figure~\ref{fig:tree} shows the depth-two tree with the naming we keep throughout.

\begin{lemma}[Node-variable form]
\label{lem:node}
A joint law of $(Y_{v})_{v}$ is an exact realization of $\W$ over $T$ uses if and
only if, along every root-to-leaf input path $x^{T}$, the $T$ node-variables on
that path, $Y_{(x_1)},\,Y_{(x_1,x_2)},\dots,Y_{(x_1,\dots,x_T)}$, are mutually
independent with $Y_{(x_1,\dots,x_t)}\sim \W(\cdot\mid x_{t})$. No constraint
links variables on distinct paths beyond the nodes they share.
\end{lemma}

\begin{proof}
Condition \eqref{eq:realize} for a fixed $x^{T}$ states exactly that the joint law
of the node-variables on that path is $\prod_{t}\W(\cdot\mid x_{t})$, which is
mutual independence with the stated marginals. Ranging over all $x^{T}$ gives one
such requirement per path, and \eqref{eq:realize} is their conjunction. Two paths
share exactly their common prefix nodes, so the only variables constrained jointly
across two paths are the shared prefix variables, whose law is fixed by either.
\end{proof}

For $\Wz$ at $T=2$, with $A=Y_{(0)}$, $B=Y_{(1)}$, $C_{x_1x_2}=Y_{(x_1,x_2)}$,
the lemma requires exactly the sixteen equalities
\begin{equation}
\label{eq:sixteen}
   \Prob(Y_{(x_1)}=y_1,\;Y_{(x_1,x_2)}=y_2)=\W(y_1\mid x_1)\,\W(y_2\mid x_2),
   \qquad x^2,y^2\in\{0,1\}^2,
\end{equation}
that is: $A\sim(\tfrac14,\tfrac34)$ and $B\sim(\tfrac12,\tfrac12)$; $A\perp C_{00}$
with $C_{00}\sim(\tfrac14,\tfrac34)$; $A\perp C_{01}$ with
$C_{01}\sim(\tfrac12,\tfrac12)$; $B\perp C_{10}$ with
$C_{10}\sim(\tfrac14,\tfrac34)$; $B\perp C_{11}$ with $C_{11}\sim(\tfrac12,\tfrac12)$.
Nothing relates $C_{10}$ to $C_{11}$, because inputs $(1,0)$ and $(1,1)$ never both
occur, and the same for $C_{00}$, $C_{01}$. That freedom is what the optimum uses.

\section{Two uses: an exact value}
\label{sec:T2}

The argument is short to state. Entropy is concave, so its minimum over the
feasible set is attained at a vertex; every vertex can be represented as a basic
feasible solution associated with a basis of nine linearly independent cells;
there are finitely many such bases and they can be exhausted; and, because every
vertex can be written with coordinates $q_i=k_i/192$ for nonnegative integers
$k_i$, comparing entropies reduces to comparing integers. That yields a lower
bound. One written-out strategy meets it from above, so the two together give the
value. The rest of this section carries that out, first shrinking the problem to
five variables so the exhaustion is feasible.

\subsection{Reduction to five variables}
\label{sec:reduce}

Drop $C_{01}$ and keep $(B,C_{10},C_{11},A,C_{00})$. Every equation in
\eqref{eq:sixteen} that does not mention $C_{01}$ becomes a linear equality on the
$2^{5}=32$ cell masses:
\begin{equation}
\label{eq:Qcon}
\begin{aligned}
   \Prob(B=b)&=\tfrac12,\\
   \Prob(B=b,\,C_{10}=0)&=\tfrac18,\\
   \Prob(B=b,\,C_{11}=0)&=\tfrac14,
\end{aligned}
\qquad (b=0,1),\qquad
   \Prob(A=a,\,C_{00}=c)=\W(a\mid 0)\,\W(c\mid 0).
\end{equation}
Let $Q$ be the set of laws on the $32$ cells satisfying \eqref{eq:Qcon}. The
system has one redundancy (the two $b$-values of the first line sum to the total
mass, as does the last line over $(a,c)$), so its rank is $9$ and $Q$ has
dimension $32-9=23$.

\begin{lemma}[Projection]
\label{lem:relax}
Let $F$ be the set of exact two-use realizations of $\Wz$ and, for $S\in F$, let
$m(S)$ be the law of $(B,C_{10},C_{11},A,C_{00})$. Then $m(F)=Q$, and
\[
   C_{2}(\Wz)\;=\;\min_{S\in F}\Ent(S)\;\ge\;\min_{q\in Q}\Ent(q).
\]
\end{lemma}

\begin{proof}
If $S\in F$, the equations \eqref{eq:sixteen} not mentioning $C_{01}$ hold, and
they are \eqref{eq:Qcon}, so $m(S)\in Q$. Conversely, given $q\in Q$, adjoin a
fair bit $C_{01}$ independent of the five variables; then $C_{01}\perp A$ and
$C_{01}\sim(\tfrac12,\tfrac12)$, so all sixteen equations hold and the extension
lies in $F$ with marginal $q$. Hence $m(F)=Q$. Dropping a coordinate cannot
increase entropy, so $\Ent(S)\ge\Ent(m(S))\ge\min_Q\Ent$ for every $S\in F$.
\end{proof}

\subsection{Complete exact enumeration}
\label{sec:enum}

Entropy is concave, so its minimum over $Q$ is attained at a vertex, and it
suffices to enumerate all vertices. Group the variables as $(b,r,c)$ with $b$ the
value of $B$, $r=(C_{10},C_{11})$ over four values and $c=(A,C_{00})$ over four
values; \eqref{eq:Qcon} are then row-sum and column-sum conditions on a
$2\times4\times4$ array.

\begin{proposition}[Structure of the bases]
\label{prop:forest}
Every vertex of $Q$ is the unique solution of \eqref{eq:Qcon} restricted to some
set of $9$ linearly independent cells (a \emph{basis}), all other cells zero. A set
of $9$ cells can be a basis only if, within each $B$-world $b\in\{0,1\}$
separately, its cells form a forest of the complete bipartite graph $K_{4,4}$ on
the four $r$-values against the four $c$-values.
\end{proposition}

\begin{proof}
The first sentence is the standard description of vertices of $\{x\ge0:Mx=b\}$
with $M$ of rank $9$. If the cells used within world $b$ contained a cycle of
$K_{4,4}$, alternating $\pm\epsilon$ around the cycle would preserve every row sum
and column sum in \eqref{eq:Qcon} (the $\pm$ cancel in pairs within each
$r$-block, each $c$-column, and the world total), so the solution would not be
unique on that support. Hence each world contributes a forest, and the two forests
together have $9$ edges.
\end{proof}

We first enumerated all pairs $(F_{0},F_{1})$ of forests of $K_{4,4}$ with
$|F_{0}|+|F_{1}|=9$, using a numerical pre-filter for speed followed by exact
rational re-solution of every retained candidate, and kept the nonnegative
solutions; the same was done over \emph{all} $\binom{32}{9}=28\,048\,800$
nine-cell subsets with no forest assumption. For an exact completeness
check, independent of any numerical step, that full sweep was then repeated in
exact integer arithmetic, as described in the proof of Theorem~\ref{thm:C2}. All
three routes produced the identical vertex set. The exact integer sweep is the
completeness argument; the two accelerated enumerations are retained as
cross-checks.

\begin{theorem}[Two-use lower bound]
\label{thm:C2}
$Q$ has exactly $16\,160$ vertices, and
\[
   \min_{q\in Q}\Ent(q)\;=\;\frac{13}{4}-\frac{3}{8}\log_{2}3\;=\;2.6556390622\ldots,
\]
attained at exactly $80$ of them, all with mass multiset
$(4,3,3,2,2,1,1)/16$. The next-smallest vertex entropy is
$2.7494996115\ldots$, a gap of $0.0938\ldots$ bits. Consequently
$C_{2}(\Wz)\ge\Ctwoval$.
\end{theorem}

\begin{proof}
The enumeration is exact. The constraint matrix has entries in $\{0,1\}$, so every
$9\times9$ minor is an integer and a basis is nonsingular iff its determinant is a
nonzero integer. Each vertex was recomputed by exact Gaussian elimination over $\Q$
and re-checked against all ten equations \eqref{eq:Qcon} (including the redundant
one), with nonnegativity checked exactly. Every coordinate is a rational whose
denominator divides $192$, so each vertex is $q_i=k_i/192$ with nonnegative
integers $k_i$ summing to $192$, and
\begin{equation}
\label{eq:intcert}
   \Ent(q)=\log_2 192-\frac{1}{192}\,
   \log_2\Bigl(\prod_{i:k_i>0} k_i^{\,k_i}\Bigr).
\end{equation}
Minimizing the entropy over the vertices is therefore \emph{exactly} equivalent to
maximizing the integer $\prod_{i:k_i>0} k_i^{k_i}$, a comparison of big integers in which
no logarithm is evaluated and no tolerance appears. Carrying it out
(\texttt{certify\_minimum.py}), the maximum is attained by exactly $80$ vertices,
all with numerator multiset $(48,36,36,24,24,12,12)$, that is masses
$(4,3,3,2,2,1,1)/16$; the runner-up multiset is $(48,42,30,24,18,12,12,6)$, of
entropy $2.7494996115\ldots$, and the maximum is strict, so the minimizing set is
exactly those $80$. Substituting the winning multiset into \eqref{eq:intcert}
gives $\tfrac{13}{4}-\tfrac38\log_2 3$. The final inequality is
Lemma~\ref{lem:relax}.

Completeness is certified without relying on any floating-point classification
or tolerance. A first pass
(\texttt{enumerate\_Q.py}, \texttt{crosscheck\_all\_subsets.py}) used a
double-precision pre-filter for speed and re-solved the survivors exactly; that
pass certifies every retained vertex exactly, but by itself does not certify that
none were discarded by the numerical filter. It was therefore repeated in exact integer
arithmetic (\texttt{exact\_enumerate\_Q.py}) over all $\binom{32}{9}=28\,048\,800$
supports. Determinants are computed by fraction-free Bareiss elimination in
$64$-bit integers: a $9\times9$ matrix with $0/1$ entries satisfies the Hadamard
bound $|\det|\le 3^{9}=19683$ and every Bareiss intermediate is a minor of the
same matrix, so $\det=0$ is an exact statement rather than a threshold.
Nonnegativity is decided by Cramer's rule with the same exact determinants.
For the exact integer sweep, we work in scaled cell-mass coordinates $x=16q$.
If $r$ denotes the right-hand side of the chosen nine independent probability
constraints, then
\[
   b:=16r=(8,2,4,2,4,1,3,3,9)^{\mathsf T}.
\]
Writing $A_i$ for the basis matrix with its $i$th column replaced by $b$, the
corresponding scaled coordinate $x_i\ge0$ precisely when $\det(A_i)$ and
$\det(A)$ have the same sign or $\det(A_i)=0$, so no tolerance enters. All of this fits in $64$-bit integers: $\|b\|_2=\sqrt{204}<15$,
so Hadamard gives $|\det(A_i)|\le\sqrt{204}\cdot3^{8}<9.4\times10^{4}$ for every
minor arising, and the products formed before each exact Bareiss division are
bounded by $2(9.4\times10^{4})^{2}<1.8\times10^{10}\ll2^{63}$. This
enumeration finds $6\,930\,944$ nonsingular bases, $77\,040$ of them with a
nonnegative solution, and exactly the same $16\,160$ vertices as the first pass.
\end{proof}

\subsection{The matching upper bound}
\label{sec:upper}

\begin{proposition}[Explicit optimal two-use realization]
\label{prop:upper}
The seven deterministic strategies of Table~\ref{tab:seven}, with the masses
shown, form an exact two-use realization of $\Wz$ with entropy exactly
$\Ctwoval$. Hence $C_{2}(\Wz)\le\Ctwoval$, and with Theorem~\ref{thm:C2},
\[
   \boxed{\,C_{2}(\Wz)=\frac{13}{4}-\frac{3}{8}\log_{2}3=2.6556390622\ldots\,}
\]
\end{proposition}

\begin{table}[h]
\centering
\small
\setlength{\tabcolsep}{7pt}
\begin{tabular}{cccccc r}
\toprule
$A$&$B$&$C_{00}$&$C_{01}$&$C_{10}$&$C_{11}$& mass\\
\midrule
1&0&1&0&1&0 & $4/16$\\
1&1&0&1&1&0 & $3/16$\\
1&1&1&1&1&1 & $3/16$\\
0&0&1&0&0&1 & $2/16$\\
1&0&1&0&1&1 & $2/16$\\
0&1&0&1&0&1 & $1/16$\\
0&1&1&1&0&0 & $1/16$\\
\bottomrule
\end{tabular}
\caption{A seven-strategy exact realization of $\Wz$ over two uses with entropy
$\tfrac{13}{4}-\tfrac38\log_2 3$. Columns are the six node-outputs of
Figure~\ref{fig:tree}. The check of all sixteen equations \eqref{eq:sixteen} is
\texttt{scripts/verify\_certificates.py}.}
\label{tab:seven}
\end{table}

\begin{proof}
The masses sum to $1$. For each input pair $x^2$ and output pair $y^2$, the total
mass of rows producing $y^2$ on $x^2$ equals $\W(y_1\mid x_1)\W(y_2\mid x_2)$:
sixteen identities, which can be verified directly from the table;
\texttt{verify\_certificates.py} performs the same check in exact arithmetic. The
entropy of the mass multiset
$(\tfrac14,\tfrac3{16},\tfrac3{16},\tfrac18,\tfrac18,\tfrac1{16},\tfrac1{16})$ is
$\tfrac{13}{4}-\tfrac38\log_2 3$ by the computation in the proof of
Theorem~\ref{thm:C2}.
\end{proof}

With the concatenation bound $C_{2}\le 2C_{1}=3$ (Proposition~\ref{prop:sub}) the
two-use gain over independent uses is exactly
\begin{equation}
\label{eq:gap}
   2C_{1}(\Wz)-C_{2}(\Wz)
   =\tfrac38\log_2 3-\tfrac14
   =\tfrac18\log_2\tfrac{27}{4}=0.3443\ldots\text{ bits.}
\end{equation}

\subsection{What the optimal two-use strategies look like}
\label{sec:opt-struct}

Let $S$ be any optimal realization. Then $\Ent(S)=\min_Q\Ent\ge\Ent(m(S))\ge
\min_Q\Ent$, so $m(S)$ is a minimizer of $\Ent$ on $Q$; by strict concavity the
minimizers are exactly the $80$ minimizing vertices, and $\Ent(S)=\Ent(m(S))$
forces $C_{01}$ to be a deterministic function of the atoms of $m(S)$. So every
optimal realization arises from one of the $80$ vertices by labeling its atoms
with $C_{01}$ so that $C_{01}$ is fair and independent of $A$. Exactly $32$ of the
$80$ admit such a labeling (in the other $48$, some $A$-fiber cannot be split into
two halves of equal mass along atom boundaries), and they yield exactly $128$
distinct optimal two-use realizations. All are supported on seven response trees
with masses $(\tfrac4{16},\tfrac3{16},\tfrac3{16},\tfrac2{16},\tfrac2{16},
\tfrac1{16},\tfrac1{16})$.

Their structure is rigid. In one $B$-world the pair $(C_{10},C_{11})$ sits at a
\emph{minimum-entropy} coupling, with conditional masses
$(\tfrac12,\tfrac14,\tfrac14)$; in the other it sits at the \emph{spread} coupling
with conditional masses $(\tfrac38,\tfrac38,\tfrac18,\tfrac18)$, the coupling at
$t=\tfrac18$ in the parametrization used for Proposition~\ref{prop:C1}, not the
minimum-entropy one; and $(A,C_{00})$ is a deterministic function of
$(B,C_{10},C_{11})$. In every one of the $80$ minimizing
vertices, and hence in every optimal realization, $C_{10}$ and $C_{11}$ are
dependent, although in one $B$-world their conditional law is the product of its
marginals (the spread coupling); no input sequence visits both nodes, so this
dependence is permitted, and the optimum exploits it. The dependence is
forced by optimality rather than by feasibility: $4\,496$ of the $16\,160$
vertices of $Q$ do satisfy $C_{10}\perp C_{11}$, so independence is compatible
with exactness, but none of them is a minimizer and the least entropy among them
is $\tfrac{11}{4}=2.75$, exceeding $C_{2}(\Wz)$ by $0.0943\ldots$ bits. We do not
claim $\tfrac{11}{4}$ to be the minimum over all independent realizations: since
the channel fixes both marginals, $C_{10}\perp C_{11}$ pins the law of
$(C_{10},C_{11})$ to the product table
$(\tfrac18,\tfrac18,\tfrac38,\tfrac38)$, so that constraint is linear and
$Q\cap\{C_{10}\perp C_{11}\}$ is again a polytope, but we have not enumerated its
vertices. The check reported here is
\texttt{scripts/verify\_independence\_bound.py}.

The strategy of Table~\ref{tab:seven} is one readable representative, built from
independent primitive coins: let $A\sim(\tfrac14,\tfrac34)$ and
$B\sim(\tfrac12,\tfrac12)$ be independent, let $U$ be a fair coin, and let $V$ be a
coin with $\Prob(V=0)=\tfrac23$. Set $Y_{(0)}=A$, $Y_{(1)}=B$, $Y_{(1,0)}=A$,
$Y_{(0,1)}=B$, and let $(Y_{(0,0)},Y_{(1,1)})$ equal $(1,1)$ if $(A,B)=(0,0)$,
$(1\oplus U,U)$ if $(0,1)$, $(1,V)$ if $(1,0)$, and $(U,U)$ if $(1,1)$. Node
$(1,0)$ simply copies $A$ and node $(0,1)$ copies $B$: each subtree reads the
first-round output of the \emph{other} branch, which no realized input path
observes. The auxiliary coins are only a convenient generative description of the
induced response-tree law; the seed $S$ is the resulting tree, whose entropy is
the seven-atom entropy above.

\section{Three uses: an explicit verified strategy}
\label{sec:T3}

For three uses the input tree has $14$ nodes and \eqref{eq:realize} becomes $64$
equations. We give an explicit $18$-atom strategy. Its interest is not only the
bound it yields but that its two-use prefix is suboptimal.
Section~\ref{sec:dynamic} takes this up, and gives a second strategy of smaller
entropy whose two-use prefix is optimal.

\begin{proposition}[Three-use certificate]
\label{prop:C3}
There is an exact three-use realization of $\Wz$ supported on $18$ deterministic
strategies with masses $(8,8,6,6,6,4,4,4,3,3,3,2,2,1,1,1,1,1)/64$, of entropy
\[
   \Cthreeval=3.8625939450\ldots
\]
The full assignment is Table~\ref{tab:t3} (Appendix~\ref{app:t3}) and satisfies all
$64$ equations \eqref{eq:realize} in exact arithmetic. Consequently
$C_{3}(\Wz)\le\Cthreeval$.
\end{proposition}

\begin{proof}
Table~\ref{tab:t3} is the certificate: it lists the $14$ node-outputs and the
rational mass of each atom, and for each input triple $x^{3}$ and output triple
$y^{3}$, summing the masses of the atoms matching $y^{3}$ along the nodes of
$x^{3}$ gives $\prod_{t}\W(y_{t}\mid x_{t})$. The ancillary script
\texttt{verify\_certificates.py} performs these $64$ checks in exact rational
arithmetic. The masses sum to $1$; the entropy is
$6-\tfrac1{64}\sum_i m_i\log m_i$ over the masses $m_i$ (in $64$ths), which
equals $\tfrac{145}{32}-\tfrac{27}{64}\log_2 3$.
\end{proof}

The two-use prefix of this strategy, its marginal on the first six
node-variables, has $8$ atoms and entropy $4-\tfrac34\log_2 3=2.8112781244\ldots$,
strictly above $C_{2}(\Wz)=2.6556\ldots$; in the prefix both $B$-worlds sit at the
spread coupling. Its third-step increment is therefore only
\[
   \bigl(\Cthreeval\bigr)-\bigl(4-\tfrac34\log_2 3\bigr)
   =\tfrac{17}{32}+\tfrac{21}{64}\log_2 3=1.0513158205\ldots,
\]
well below $C_1(\Wz)=\tfrac32$.

\section{Bounds that hold for every horizon}
\label{sec:bounds}

\begin{proposition}[Concatenation / subadditivity]
\label{prop:sub}
For all $m,n\ge1$, $\;C_{m+n}(\W)\le C_{m}(\W)+C_{n}(\W)$. Hence
$\Cinf(\W)=\lim_{T}\CT(\W)/T$ exists and equals $\inf_{T}\CT(\W)/T$.
\end{proposition}

\begin{proof}
Given optimal independent realizations $S_{m},S_{n}$ of the first $m$ and last $n$
uses, run $S_m$ on inputs $1..m$ and $S_n$ on inputs $m{+}1..m{+}n$. The result is
prefix-causal and, because the two are independent and each input block sees only
its own realization, satisfies \eqref{eq:realize} for $m+n$ uses, with entropy
$C_m+C_n$. Fekete's lemma gives the limit.
\end{proof}

\begin{proposition}[Path lower bound]
\label{prop:lb}
For every $1\le k\le T$, $\;\CT(\W)\ge (T-k)\hstar(\W)+C_{k}(\W)$. In particular
\begin{equation}
\label{eq:lbtwo}
   \CT(\Wz)\;\ge\;T+\frac54-\frac38\log_{2}3\;=\;T+0.6556390622\ldots
   \qquad\text{for every } T\ge2.
\end{equation}
\end{proposition}

\begin{proof}
Let $x_{*}$ attain $\hstar$. Fix the first $T-k$ inputs to $x_{*}$ and let $U$ be
the resulting outputs; by \eqref{eq:realize} on this prefix, $U$ is $T-k$
independent draws of $\W(\cdot\mid x_*)$, so $\Ent(U)=(T-k)\hstar$. Let $R$ be the
restriction of the drawn strategy to the $k$-level subtree below this prefix. For
each suffix path $z^{k}$, the full path (prefix, $z^{k}$) has its $T$ node-variables
mutually independent by Lemma~\ref{lem:node}; conditioning on $U=u$, for any $u$
with $\Prob(U=u)>0$, therefore leaves the $k$ suffix variables mutually
independent with marginals $\W(\cdot\mid z_t)$, so the conditional law of $R$
given $U=u$ is an exact $k$-use realization and $\Ent(R\mid U=u)\ge C_{k}$; the
conditional entropy below averages over exactly those $u$. Both $U$ and $R$ are functions
of the drawn strategy $S$, whence
$\Ent(S)\ge\Ent(U,R)=\Ent(U)+\Ent(R\mid U)\ge(T-k)\hstar+C_{k}$.

For $\Wz$ we have $\hstar=1$. Taking $k=1$, with $C_1(\Wz)=\tfrac32$
(Proposition~\ref{prop:C1}), gives $\CT(\Wz)\ge T+\tfrac12$ for every $T\ge1$, with
equality at $T=1$. If $T\ge2$ we may take $k=2$; since $C_2(\Wz)\ge\Ctwoval$ by
Theorem~\ref{thm:C2},
\[
   \CT(\Wz)\;\ge\;(T-2)+\Ctwoval\;=\;T+\addgap ,
\]
which is~\eqref{eq:lbtwo}, and is stronger than the case $k=1$.
\end{proof}

At $T=2$ the right-hand side of~\eqref{eq:lbtwo} is $C_2(\Wz)$ itself, and at
$T=3$ it gives $C_3(\Wz)\ge\tfrac{17}{4}-\tfrac38\log_2 3=3.6556390622\ldots$. The
bound does not extend to $T=1$, where its right-hand side, $1.6556\ldots$, exceeds
$C_1(\Wz)=\tfrac32$.

\begin{figure}[h]
\centering
\begin{tikzpicture}[x=3.8cm/1,y=1.4cm/1,>={Stealth[length=2mm]},font=\small]
  \pgfmathsetmacro{\xa}{0.6}
  \pgfmathsetmacro{\xb}{3.4}
  \pgfmathsetmacro{\ya}{0}
  \pgfmathsetmacro{\yb}{4.5}
  \foreach \yy in {1,2,3,4} \draw[black!12] (\xa,\yy) -- (\xb,\yy);
  \foreach \xx in {1,2,3} \draw[black!12] (\xx,\ya) -- (\xx,\yb);
  \draw[->] (\xa,\ya) -- (\xb,\ya) node[right] {horizon $T$};
  \draw[->] (\xa,\ya) -- (\xa,\yb) node[above] {bits};
  \foreach \xx in {1,2,3} \draw (\xx,\ya)+(0,-0.05) -- +(0,0.05) node[below=2pt,font=\footnotesize] {\xx};
  \foreach \yy in {0,1,2,3,4} \draw (\xa,\yy)+(-0.03,0) -- +(0.03,0) node[left=2pt,font=\footnotesize] {\yy};
  \draw[thick,dotted] (\xa,\xa) -- (\xb,\xb)
      node[anchor=west,font=\footnotesize] {floor $T\hstar=T$};
  \draw[thick,dashed] (2,2.6556390622) -- (\xb,{\xb+0.6556390622})
      node[anchor=west,font=\footnotesize,align=left]
      {path lower bound\\ $T+\addgap$\\ ($T\ge2$)};
  \fill (1,1.5) circle (1.7pt);
  \fill (2,2.6556390622) circle (1.7pt);
  \draw[fill=white,line width=0.7pt] (3,3.8588193369) +(-1.7pt,-1.7pt) rectangle +(1.7pt,1.7pt);
  \draw[black!50,thin] (1,1.5) -- (1.12,1.02);
  \node[anchor=north west,font=\footnotesize] at (1.12,1.02) {$C_1=\tfrac32$ (exact)};
  \node[anchor=south east,font=\footnotesize] at (1.96,2.72)
     {$C_2=\tfrac{13}{4}-\tfrac38\log_2 3$ (exact)};
  \node[anchor=south east,font=\footnotesize] at (2.96,3.95)
     {$C_3\le\Uthree\approx3.8588$};
\end{tikzpicture}
\caption{Values and bounds established here for $\Wz$. The one- and two-use points
are exact; the three-use marker is the upper bound $\Uthree$ of
Proposition~\ref{prop:optprefix} (the exact value of $C_3(\Wz)$ is not claimed).
For $T\ge2$ every realization lies on or above the dashed path lower
bound~\eqref{eq:lbtwo}, which is drawn from $T=2$ because it does not hold at
$T=1$; the dotted line is the trivial floor. The results here confine the
asymptotic slope $\Cinf$ to $[1,\,\Uthree/3]$, where $\Uthree/3\approx1.2863$
(Section~\ref{sec:open}).}
\label{fig:bounds}
\end{figure}
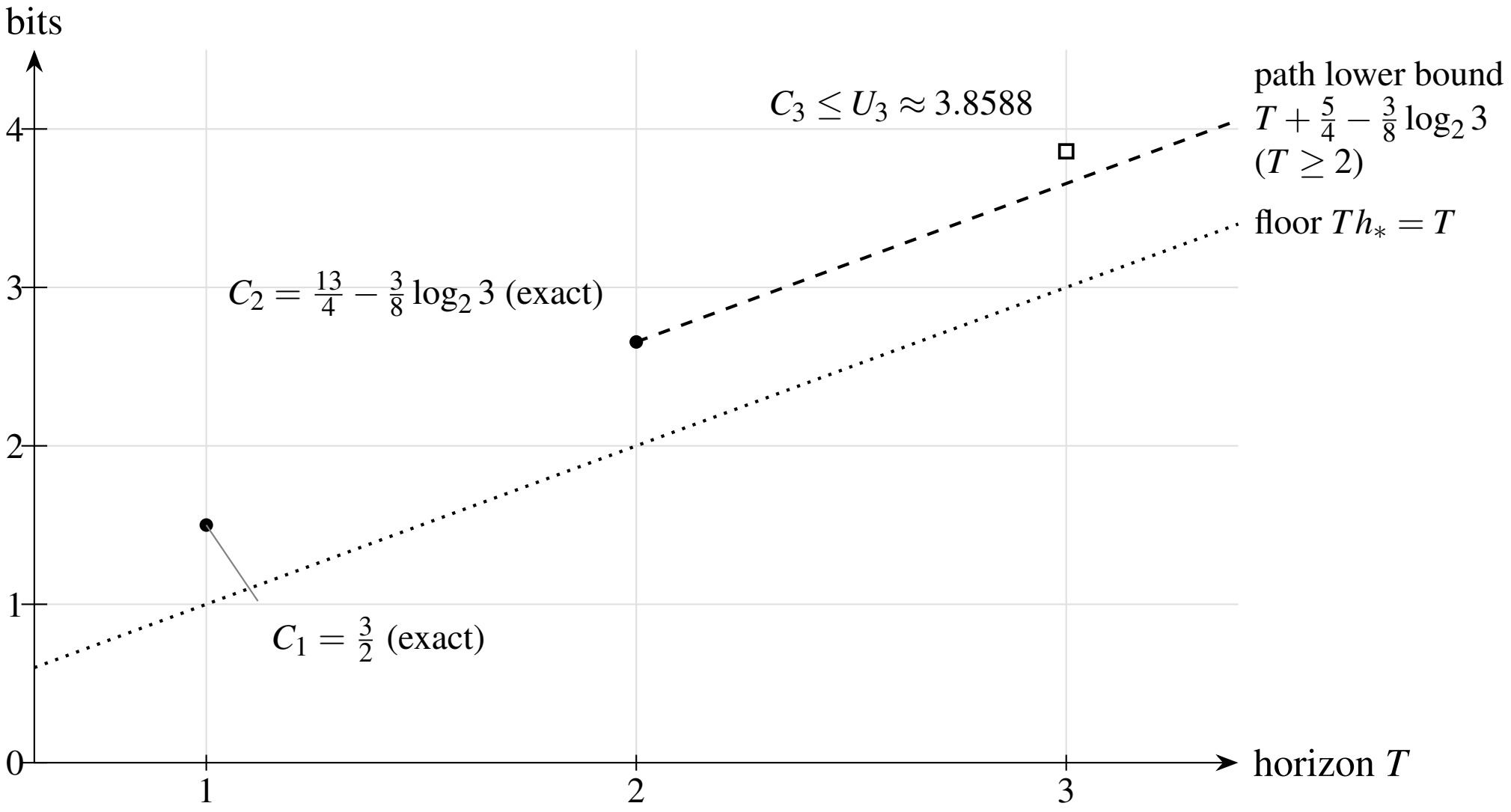

Setting $D_{T}\eqdef \CT-T\hstar$: $D_{T}\ge0$, $D_{T}$ is nondecreasing and
subadditive, and $\Cinf=\hstar+\lim_{T}D_{T}/T$. For $\Wz$, $D_1=\tfrac12$, and
$D_T\ge D_2=\addgap$ for every $T\ge2$. Figure~\ref{fig:bounds} collects the values
and bounds established here for $\Wz$.

\section{Three-use constructions and their two-use prefixes}
\label{sec:dynamic}

\begin{proposition}
\label{prop:dynamic}
There is an exact three-use realization of $\Wz$ whose entropy,
$\Cthreeval=3.8625\ldots$, is strictly below the concatenation bound
$C_2(\Wz)+C_1(\Wz)=4.1556\ldots$, and whose two-use prefix has entropy
$4-\tfrac34\log_2 3=2.8112\ldots$, strictly above $C_2(\Wz)=2.6556\ldots$.
\end{proposition}

\begin{proof}
Proposition~\ref{prop:C3} supplies the realization and its entropy; the prefix
entropy is computed from Table~\ref{tab:t3} by marginalizing to the first six
columns; $C_2(\Wz)$ is Proposition~\ref{prop:upper}.
\end{proof}

In this construction the two-use prefix has entropy $0.1556\ldots$ above the
two-use optimum, while the incremental entropy of the third level is only
$1.0513\ldots$, below $C_1(\Wz)=\tfrac32$. These are properties of
one example: they do not show that a suboptimal prefix is necessary, or that it is
an advantage. Conjecture~14 of version~1 of this paper stated that every three-use
realization of $\Wz$ whose two-use prefix is one of the $128$ optimal two-use
realizations has entropy strictly greater than $\Cthreeval$. That conjecture is
false.

\begin{proposition}[Counterexample to Conjecture~14 of version~1]
\label{prop:optprefix}
There is an exact three-use realization of $\Wz$, supported on $18$ deterministic
strategies, whose two-use prefix is entropy-optimal and whose entropy is
\begin{equation}
\label{eq:U3}
   \Uthree\;\eqdef\;\frac{151}{32}
     -\frac{15\log_{2}3+5\log_{2}5+7\log_{2}7}{64}
   \;\approx\;3.8588193369\;<\;\Cthreeval .
\end{equation}
Consequently $C_3(\Wz)\le\Uthree$ and
$\Cinf(\Wz)\le C_3(\Wz)/3\le\Uthree/3\approx1.2862731123$.
\end{proposition}

\begin{proof}
Table~\ref{tab:optprefix} (Appendix~\ref{app:t3}) lists the $18$ atoms. Their
masses in $64$ths, in the order of the rows, are $8$, $8$, $7$, $6$, $5$, $4$, $4$,
$4$, $3$, $3$, $3$, $2$, $2$, $1$, $1$, $1$, $1$ and $1$; they are positive and sum
to $64$. For each input triple $x^{3}$ and output triple $y^{3}$, summing
the masses of the atoms matching $y^{3}$ along the nodes of $x^{3}$ gives
$\prod_{t}\W(y_{t}\mid x_{t})$. These are the $64$ equations~\eqref{eq:realize}, so
the strategy is an exact three-use realization; they can be verified directly from
the table, and the ancillary script \texttt{verify\_optimal\_prefix.py} performs
the $64$ checks in exact integer arithmetic.

Summing those equations over $y_3$ gives the sixteen
equations~\eqref{eq:sixteen}, so the two-use prefix, the marginal on the first six
columns, is an exact two-use realization. Merging the atoms that agree on those
columns leaves seven atoms with masses
$(16,12,12,8,8,4,4)/64=(4,3,3,2,2,1,1)/16$. By Proposition~\ref{prop:upper} the
entropy of this mass multiset is $\Ctwoval=C_2(\Wz)$, so the prefix is
entropy-optimal.

Write $m_i$ for the masses in $64$ths. The entropy is
$6-\tfrac1{64}\log_2\prod_i m_i^{m_i}$, and
\[
   \prod_i m_i^{m_i}=2^{82}\,3^{15}\,5^{5}\,7^{7},
\]
which gives $6-\tfrac{82}{64}-\tfrac1{64}(15\log_2 3+5\log_2 5+7\log_2 7)=\Uthree$.
For the strategy of Table~\ref{tab:t3} the same product is $2^{94}\,3^{27}$. The
strict inequality in~\eqref{eq:U3} is therefore equivalent to
$2^{82}\,3^{15}\,5^{5}\,7^{7}>2^{94}\,3^{27}$, that is, to
$5^{5}\,7^{7}>2^{12}\,3^{12}$, and indeed $2\,573\,571\,875>2\,176\,782\,336$. The
bound on $\Cinf$ follows from Proposition~\ref{prop:sub}.
\end{proof}

With~\eqref{eq:lbtwo} at $T=3$, the results of this paper give
\begin{equation}
\label{eq:C3range}
   \frac{17}{4}-\frac38\log_{2}3\;\le\;C_3(\Wz)\;\le\;\Uthree ,
\end{equation}
numerically $3.6556390622\le C_3(\Wz)\le3.8588193369$.

Proposition~\ref{prop:optprefix} disproves the quantitative claim of the earlier
conjecture. It does not settle the following question, which remains open:
\emph{can an entropy-optimal three-use realization of $\Wz$ have an
entropy-optimal two-use prefix?} The question is decidable in principle, by
comparing $C_3(\Wz)$ with the least entropy of a three-use realization whose
two-use prefix is optimal. For a fixed prefix, the third-level
labels at distinct nodes enter disjoint sets of constraints, so the
minimum-entropy extension is a minimum over refinements of the prefix atoms
subject to one subset-sum condition per node and cell, and there are finitely
many optimal prefixes. We have not carried out that computation. We do not claim
that either three-use realization given here is entropy-optimal, and we do not
claim a value for $C_3(\Wz)$.

\section{Discussion and open problems}
\label{sec:open}

Taken together, the preceding sections determine $C_1(\Wz)$ and $C_2(\Wz)$ exactly,
describe every optimal two-use strategy, and bound $C_3(\Wz)$ and $\Cinf(\Wz)$ from
above, while leaving the asymptotic rate undetermined. In summary:
\begin{itemize}[itemsep=2pt,topsep=2pt]
  \item $C_1(\Wz)=\tfrac32$ (Proposition~\ref{prop:C1}).
  \item $C_2(\Wz)=\Ctwoval$, the vertex exhaustion of Theorem~\ref{thm:C2} meeting
  the explicit strategy of Proposition~\ref{prop:upper}. The gain over two
  independent uses is exactly $\tfrac18\log_2\tfrac{27}{4}$ bits \eqref{eq:gap}.
  \item The $128$ optimal two-use realizations and their seven-atom structure
  (Section~\ref{sec:opt-struct}).
  \item An explicit $18$-atom three-use strategy of entropy $\Cthreeval$, verified
  against all $64$ equations (Proposition~\ref{prop:C3}), which is cheaper than
  concatenation although its two-use prefix is strictly suboptimal
  (Proposition~\ref{prop:dynamic}).
  \item A second explicit $18$-atom three-use strategy, of smaller entropy
  $\Uthree$ and with an optimal two-use prefix (Proposition~\ref{prop:optprefix}),
  whence $\Cinf(\Wz)\le C_3(\Wz)/3\le\Uthree/3\approx1.2862731123$.
  \item Subadditivity, and the path lower bound $\CT(\Wz)\ge T+\addgap$ for every
  $T\ge2$ (Propositions~\ref{prop:sub}, \ref{prop:lb}).
\end{itemize}

\paragraph{Open.}
The central quantity left undetermined is the asymptotic rate. The results
here give only
\[
   1\ \le\ \Cinf(\Wz)\ \le\ \tfrac13\,\Uthree\ \approx\ 1.2862731123,
\]
the lower bound from $\hstar=1$ and the upper bound from the three-use strategy of
Proposition~\ref{prop:optprefix}.
With $D_T=\CT-T$, the question is whether $D_T=o(T)$ (so $\Cinf=1$) or $D_T$ grows
linearly (so $\Cinf>1$). The path bound gives only $D_T\ge\addgap$ for $T\ge2$
and is silent on the rate; subadditivity gives $\Cinf\le C_k/k$ for each $k$. Two complementary
directions could resolve this dichotomy.
\begin{enumerate}[itemsep=2pt,topsep=2pt]
  \item \emph{Constructive.} Is there a family with $\CT(\Wz)\le T+o(T)$, ideally
  $T+O(\log T)$ or $T+O(1)$? In the two three-use constructions given here
  the third step adds $1.0513\ldots$ bits (Proposition~\ref{prop:C3}) and
  $\Uthree-C_2(\Wz)=1.2031\ldots$ bits (Proposition~\ref{prop:optprefix}), in both
  cases less than $C_1(\Wz)=\tfrac32$; they do not show whether the per-step increments can be kept
  low enough for the excess to be sublinear. One possible target is a self-similar construction
  whose per-step increment tends to $\hstar$.
  \item \emph{Obstruction.} Is there $\delta>0$ with $\CT(\Wz)\ge(1+\delta)T-O(1)$?
  The path argument of Proposition~\ref{prop:lb} yields only $D_T\ge D_k$ for
  $k<T$, so on its own it cannot produce growth; any such bound must use more than
  the entropy of one path at a time. One possible source of stronger lower bounds
  is the exact divisibility structure: small-mass path events (like $\tfrac1{16}$ at $T=2$) may force atoms that
  a pure entropy count would not. That this accounts for the difference at $T=2$
  between the path bound $\tfrac52$ (the case $k=1$) and
  $C_2(\Wz)=\tfrac{13}{4}-\tfrac38\log_2 3$ is a hypothesis; we have not proved it.
\end{enumerate}
Two further questions are natural: whether an entropy-optimal three-use
realization of $\Wz$ can have an entropy-optimal two-use prefix
(Section~\ref{sec:dynamic}), and the exact value of $C_3(\Wz)$. Both are finite
computations we have not performed.

A word on what is not being asserted. Neither $18$-atom three-use strategy is
claimed to be optimal, and the bounds above do not decide whether $\Cinf(\Wz)$
equals $1$ or exceeds it. We attempt no classification of $\CT$ for general
channels, and no claim of priority beyond the qualified statement of
Section~\ref{sec:related}.

\appendix
\section{The three-use certificates}
\label{app:t3}

Table~\ref{tab:t3} lists the $18$ atoms of the strategy of
Proposition~\ref{prop:C3}, and Table~\ref{tab:optprefix} the $18$ atoms of the
strategy of Proposition~\ref{prop:optprefix}. Columns are the outputs at the $14$ nodes of the depth-three input tree, in the
order $(0),(1),(00),(01),(10),(11),(000),\dots,(111)$; the last column is the
rational mass. For both strategies all $64$ constraints \eqref{eq:realize} hold
exactly. For Table~\ref{tab:t3} the machine check is
\texttt{verify\_certificates.py}, and the certificate itself is stored under
\texttt{results/certificates/} in the ancillary files. For
Table~\ref{tab:optprefix} it is \texttt{verify\_optimal\_prefix.py}, which contains
the certificate.

\begin{table}[h]
\centering
\small
\setlength{\tabcolsep}{3pt}
\begin{tabular}{cccccc cccccccc r}
\toprule
$0$&$1$&$00$&$01$&$10$&$11$&$000$&$001$&$010$&$011$&$100$&$101$&$110$&$111$& mass\\
\midrule
1&0&1&0&1&1&0&0&1&1&1&1&1&0 & $8/64$\\
1&1&1&1&1&0&1&1&1&0&1&0&1&0 & $8/64$\\
1&0&0&0&1&0&1&0&0&0&0&0&1&0 & $6/64$\\
1&1&1&1&1&1&1&0&0&1&0&1&1&0 & $6/64$\\
1&1&1&1&1&1&1&1&1&1&1&1&1&1 & $6/64$\\
0&0&1&0&0&1&1&0&1&0&1&0&0&1 & $4/64$\\
0&1&1&1&0&0&1&1&1&0&1&0&1&1 & $4/64$\\
1&1&1&1&1&0&1&0&1&0&1&0&0&1 & $4/64$\\
1&0&0&0&1&0&0&1&1&0&1&0&0&1 & $3/64$\\
1&0&0&0&1&0&1&1&1&0&1&0&1&1 & $3/64$\\
1&0&1&0&1&1&1&1&1&1&1&1&1&1 & $3/64$\\
0&0&0&0&0&0&1&0&0&1&0&1&1&0 & $2/64$\\
0&1&1&1&0&1&0&0&0&1&0&1&0&0 & $2/64$\\
0&0&0&0&0&0&0&1&1&1&1&1&0&1 & $1/64$\\
0&0&0&0&0&0&1&1&1&1&1&1&1&1 & $1/64$\\
0&1&1&1&0&1&0&1&1&1&1&1&0&1 & $1/64$\\
0&1&1&1&0&1&1&1&1&1&1&1&0&1 & $1/64$\\
1&0&1&0&1&1&0&1&1&1&1&1&1&1 & $1/64$\\
\bottomrule
\end{tabular}
\caption{An exact three-use realization of $\Wz$ with entropy
$\tfrac{145}{32}-\tfrac{27}{64}\log_2 3$.}
\label{tab:t3}
\end{table}

\begin{table}[h]
\centering
\small
\setlength{\tabcolsep}{3pt}
\begin{tabular}{cccccc cccccccc r}
\toprule
$0$&$1$&$00$&$01$&$10$&$11$&$000$&$001$&$010$&$011$&$100$&$101$&$110$&$111$& mass\\
\midrule
1&1&1&1&1&0&0&0&1&1&1&1&1&0 & $8/64$\\
1&0&1&0&1&1&1&1&1&0&1&0&1&0 & $8/64$\\
1&1&1&1&1&1&1&0&1&0&1&0&1&0 & $7/64$\\
1&0&0&0&1&0&1&0&0&1&0&1&1&0 & $6/64$\\
1&1&1&1&1&1&1&1&0&0&0&0&1&1 & $5/64$\\
0&0&1&0&0&1&1&0&1&0&1&0&0&1 & $4/64$\\
0&1&1&1&0&0&1&1&1&0&1&0&0&1 & $4/64$\\
1&0&1&0&1&1&1&1&1&0&1&0&1&1 & $4/64$\\
1&0&0&0&1&0&0&1&1&1&1&1&0&1 & $3/64$\\
1&0&0&0&1&0&1&1&1&1&1&1&1&1 & $3/64$\\
1&1&1&1&1&1&1&0&1&1&1&1&0&1 & $3/64$\\
0&0&0&0&0&0&1&0&0&1&0&1&1&0 & $2/64$\\
0&1&1&1&0&0&0&0&0&1&0&1&1&1 & $2/64$\\
0&0&0&0&0&0&0&1&1&1&1&1&0&1 & $1/64$\\
0&0&0&0&0&0&1&1&1&1&1&1&1&1 & $1/64$\\
0&1&1&1&0&0&0&1&1&1&1&1&1&1 & $1/64$\\
0&1&1&1&0&0&1&1&1&1&1&1&1&1 & $1/64$\\
1&1&1&1&1&1&0&1&0&1&0&1&0&0 & $1/64$\\
\bottomrule
\end{tabular}
\caption{A second exact three-use realization of $\Wz$, with an entropy-optimal
two-use prefix and entropy $\Uthree\approx3.8588193369$, equation~\eqref{eq:U3}.}
\label{tab:optprefix}
\end{table}

\section{Reproducibility}
\label{app:repro}
The ancillary files accompanying this submission contain, in \texttt{scripts/},
the programs supporting the computational claims and exact checks used in the
paper: \texttt{verify\_certificates.py} (self-contained exact
re-check of Tables~\ref{tab:seven} and~\ref{tab:t3}, seconds);
\texttt{exact\_enumerate\_Q.py} (the enumeration of
Theorem~\ref{thm:C2} with exact integer basis classification and nonnegativity
tests),
together with \texttt{enumerate\_Q.py} and \texttt{crosscheck\_all\_subsets.py}
(two faster float-filtered enumerations that produce the same vertex set); \texttt{analyze\_Q.py} and
\texttt{analyze\_minimizers.py} (vertex entropies, the $80$ minimizers, the $32$
of them that admit a valid $C_{01}$ extension, and the $128$ optimal realizations of
Section~\ref{sec:opt-struct}); \texttt{certify\_minimum.py} (the integer certificate
\eqref{eq:intcert} for the entropy minimum); \texttt{construct\_T3\_b.py} with
\texttt{verify\_T3.py} (the search that produced Table~\ref{tab:t3}, and an exact
check of the file which that search writes and which must be generated first); and
\texttt{verify\_optimal\_prefix.py} (self-contained exact check of
Table~\ref{tab:optprefix}, of its two-use prefix and of the strict inequality
in~\eqref{eq:U3}, seconds; run separately).
\texttt{python3 reproduce.py} runs the fast exact checks;
\texttt{-{}-full} additionally reruns the accelerated enumerations and the three-use
search. The exact completeness sweep is \texttt{exact\_enumerate\_Q.py}, run
separately because it is substantially slower.
All computer-assisted checks entering proved statements use rational or exact
integer arithmetic; displayed decimals are taken from $50$-digit evaluations of closed
forms, which are rational combinations of $1$, $\log_2 3$, $\log_2 5$ and
$\log_2 7$.


\begin{thebibliography}{99}\small

\bibitem{KnuthYao76} D.~E. Knuth and A.~C. Yao, ``The complexity of nonuniform
random number generation,'' in \emph{Algorithms and Complexity: New Directions
and Recent Results}, J.~F. Traub, Ed. Academic Press, 1976, pp. 357--428.

\bibitem{Kuhn53} H.~W. Kuhn, ``Extensive games and the problem of information,''
in \emph{Contributions to the Theory of Games}, vol.~II, Annals of Mathematics
Studies 28. Princeton University Press, 1953, pp. 193--216.

\bibitem{MSZ13} M.~Maschler, E.~Solan, and S.~Zamir, \emph{Game Theory}.
Cambridge University Press, 2013, ch.~6.

\bibitem{Vidyasagar12} M.~Vidyasagar, ``A metric between probability
distributions on finite sets of different cardinalities and applications to
order reduction,'' \emph{IEEE Trans. Automat. Control}, vol.~57, no.~10, 2012.

\bibitem{KSS15} M.~Kova\v{c}evi\'c, I.~Stanojevi\'c, and V.~\v{S}enk, ``On the
entropy of couplings,'' \emph{Information and Computation}, vol.~242,
pp. 369--382, 2015; arXiv:1303.3235.

\bibitem{KDVH17} M.~Kocaoglu, A.~G. Dimakis, S.~Vishwanath, and B.~Hassibi,
``Entropic causal inference,'' in \emph{Proc. AAAI}, 2017.

\bibitem{CGV19} F.~Cicalese, L.~Gargano, and U.~Vaccaro, ``Minimum-entropy
couplings and their applications,'' \emph{IEEE Trans. Inf. Theory}, vol.~65,
2019.

\bibitem{Li21} C.~T. Li, ``Efficient approximate minimum entropy coupling of
multiple probability distributions,'' \emph{IEEE Trans. Inf. Theory}, vol.~67,
2021.

\bibitem{Compton22} S.~Compton, ``A tighter approximation guarantee for greedy
minimum entropy coupling,'' in \emph{Proc. IEEE ISIT}, 2022.

\bibitem{CKQGK23} S.~Compton, D.~Katz, B.~Qi, K.~Greenewald, and M.~Kocaoglu,
``Minimum-entropy coupling approximation guarantees beyond the majorization
barrier,'' in \emph{Proc. AISTATS}, 2023; arXiv:2302.11838.

\bibitem{NeymanOkada00} A.~Neyman and D.~Okada, ``Repeated games with bounded
entropy,'' \emph{Games and Economic Behavior}, vol.~30, no.~2, pp. 228--247,
2000.

\bibitem{HNU16} P.~Hub\'a\v{c}ek, M.~Naor, and J.~Ullman, ``When can limited
randomness be used in repeated games?'' \emph{Theory of Computing Systems},
vol.~59, no.~4, pp. 722--746, 2016.

\bibitem{ValizadehGohari19} M.~Valizadeh and A.~Gohari, ``Playing games with
bounded entropy,'' \emph{Games and Economic Behavior}, vol.~115, pp. 363--380,
2019.

\bibitem{HalpernPass15} J.~Y. Halpern and R.~Pass, ``Algorithmic rationality:
Game theory with costly computation,'' \emph{Journal of Economic Theory},
vol.~156, pp. 246--268, 2015.

\bibitem{Wyner75} A.~D. Wyner, ``The common information of two dependent random
variables,'' \emph{IEEE Trans. Inf. Theory}, vol.~21, no.~2, pp. 163--179, 1975.

\bibitem{BSST02} C.~H. Bennett, P.~W. Shor, J.~A. Smolin, and A.~V. Thapliyal,
``Entanglement-assisted capacity of a quantum channel and the reverse Shannon
theorem,'' \emph{IEEE Trans. Inf. Theory}, vol.~48, no.~10, pp. 2637--2655, 2002.

\bibitem{Winter02} A.~Winter, ``Compression of sources of probability
distributions and density operators,'' arXiv:quant-ph/0208131, 2002.

\bibitem{Cuff13} P.~Cuff, ``Distributed channel synthesis,'' \emph{IEEE Trans.
Inf. Theory}, vol.~59, no.~11, pp. 7071--7096, 2013.

\bibitem{CPC10} P.~Cuff, H.~H. Permuter, and T.~M. Cover, ``Coordination
capacity,'' \emph{IEEE Trans. Inf. Theory}, vol.~56, no.~9, pp. 4181--4206, 2010.

\bibitem{HJMR10} P.~Harsha, R.~Jain, D.~McAllester, and J.~Radhakrishnan, ``The
communication complexity of correlation,'' \emph{IEEE Trans. Inf. Theory},
vol.~56, no.~1, pp. 438--449, 2010.

\bibitem{LiElGamal18} C.~T. Li and A.~El~Gamal, ``Strong functional
representation lemma and applications to coding theorems,'' \emph{IEEE Trans.
Inf. Theory}, vol.~64, no.~11, pp. 6967--6978, 2018.

\bibitem{KLEG14} G.~R. Kumar, C.~T. Li, and A.~El~Gamal, ``Exact common
information,'' in \emph{Proc. IEEE ISIT}, 2014, pp. 161--165.

\bibitem{YuTan20} L.~Yu and V.~Y.~F. Tan, ``Exact channel synthesis,''
\emph{IEEE Trans. Inf. Theory}, vol.~66, no.~5, pp. 2799--2818, 2020.

\bibitem{YuAnantharam22} L.~Yu and V.~Anantharam, ``Sequential channel
synthesis,'' \emph{IEEE Trans. Inf. Theory}, vol.~69, no.~5, pp. 2779--2795,
2023; arXiv:2202.03100.

\bibitem{ElGamalKim11} A.~El~Gamal and Y.-H. Kim, \emph{Network Information
Theory}. Cambridge University Press, 2011.


\bibitem{KollerMegiddo96} D.~Koller and N.~Megiddo, ``Finding mixed strategies
with small supports in extensive form games,'' \emph{International Journal of
Game Theory}, vol.~25, no.~1, pp. 73--92, 1996.

\bibitem{BBKTW94} S.~Ben-David, A.~Borodin, R.~Karp, G.~Tardos, and
A.~Wigderson, ``On the power of randomization in on-line algorithms,''
\emph{Algorithmica}, vol.~11, pp. 2--14, 1994.

\bibitem{MainRandour22} J.~C.~A. Main and M.~Randour, ``Different strokes in
randomised strategies: Revisiting Kuhn's theorem under finite-memory
assumptions,'' in \emph{Proc. CONCUR}, LIPIcs vol.~243, 2022, pp. 22:1--22:18;
journal version \emph{Information and Computation}, vol.~301, 2024.

\bibitem{ShkelYadav23} Y.~Y. Shkel and A.~K. Yadav, ``Information spectrum
converse for minimum entropy couplings and functional representations,'' in
\emph{Proc. IEEE ISIT}, 2023, pp. 66--71; arXiv:2305.05745.

\bibitem{HanHoshi97} T.~S. Han and M.~Hoshi, ``Interval algorithm for random
number generation,'' \emph{IEEE Trans. Inf. Theory}, vol.~43, no.~2,
pp. 599--611, 1997.

\bibitem{DraperSaad25} T.~Draper and F.~Saad, ``Efficient online random sampling
via randomness recycling,'' in \emph{Proc. ACM-SIAM Symposium on Discrete
Algorithms (SODA)}, 2026, pp. 2473--2511; arXiv:2505.18879.

\bibitem{YanoYasutomi11} K.~Yano and K.~Yasutomi, ``Realization of an ergodic
Markov chain as a random walk subject to a synchronizing road coloring,''
\emph{Journal of Applied Probability}, vol.~48, no.~3, pp. 766--777, 2011;
arXiv:1006.0534.

\bibitem{YanoYasutomi12} K.~Yano and K.~Yasutomi, ``Random walk in a finite
directed graph subject to a synchronizing road coloring,'' in \emph{Statistical
Mechanics and Random Walks: Principles, Processes and Applications}, Nova
Science Publishers, 2012, ch.~14, pp. 421--432; arXiv:1105.1095.

\bibitem{Li24} C.~T. Li, ``Channel simulation: Theory and applications to
lossy compression and differential privacy,'' \emph{Foundations and Trends in
Communications and Information Theory}, vol.~21, no.~6, pp. 847--1106, 2024.

\end{thebibliography}
\end{document}